\documentclass[twocolumn,10pt,aps,prl,amsmath,amssymb]{revtex4-2}
\usepackage{iftex}
\ifPDFTeX
\fi
\usepackage{graphicx,xcolor,indentfirst,etoolbox,float}
\ifPDFTeX\usepackage{microtype}\fi
\usepackage[normalem]{ulem}
\usepackage{hyperref}
\definecolor{YinshuaiBlue}{RGB}{130,143,199}
\hypersetup{
  colorlinks=true,linkcolor=blue,citecolor=blue,urlcolor=blue,
  pdftitle={Differentiable Variational Projector Quantum Monte Carlo: Accurate Simulation of the Hubbard Model},
  pdfauthor={Shao-Hang Shi, Cong Zhang, Xiaodong Wang, Shi-Xin Zhang, Zi-Xiang Li}
}

\begin{document}

\title{Differentiable Variational Projector Quantum Monte Carlo: Accurate Simulation of the Hubbard Model}

\author{Shao-Hang Shi$^{1,2}$}
\author{Cong Zhang$^{1,2}$}

\author{Xiaodong Wang$^{1,2}$}

\author{Shi-Xin Zhang$^{1}$}
\email{shixinzhang@iphy.ac.cn}
\author{Zi-Xiang Li$^{1,2}$}
\email{zixiangli@iphy.ac.cn}

\affiliation{$^1$Beijing National Laboratory for Condensed Matter Physics \& Institute of Physics, Chinese Academy of Sciences, Beijing 100190, China}
\affiliation{$^2$University of Chinese Academy of Sciences, Beijing 100049, China}

\date{December 13, 2026}
\begin{abstract}
We introduce variational projector quantum Monte Carlo (VPQMC), a differentiable framework that combines Gutzwiller-projected trial wave functions with finite imaginary-time evolution. Rather than pre-optimizing a static ansatz, VPQMC directly minimizes the projected energy via automatic differentiation, accelerating imaginary-time relaxation, avoiding local-minimum trapping, and achieving  convergence to the ground state at short projection times while keeping the sign problem tractable. Applied to the $1/8$-doped two-dimensional Hubbard model, VPQMC confirms robust filled stripes at $t'=0$ up to $16\times 16$ lattices and reveals a dominant $2/3$-filled stripe at $t'/t=-0.2$ on periodic lattices up to $32\times 32$, attaining state-of-the-art energies. Together, these results shed crucial light on competing stripe orders in the doped Hubbard model and establish VPQMC as a versatile, high-precision paradigm for strongly correlated systems.
\end{abstract}
\maketitle
\clubpenalty=10000
\widowpenalty=10000
\displaywidowpenalty=10000
\brokenpenalty=5000

\textcolor{YinshuaiBlue}{\it Introduction}--- Unraveling the exotic quantum many-body phenomena emerging from strongly correlated electronic systems remains a central challenge in modern condensed matter physics. As an archetypal model of strong correlations, the Hubbard model hosts a Mott insulating phase at half-filling and is widely expected to capture the essential physics of high-$T_c$ superconductivity (SC) in cuprates~\cite{Keimer2015Review,Qin2022HubbardReview,Kivelson2022HubabrdReview}. However, achieving an accurate understanding of the model, particularly in the doped regime in two and higher dimensions, is severely impeded by the scarcity of efficient and unbiased computational approaches. Exact diagonalization is fundamentally restricted by the exponential growth of the Hilbert space. Although extensive progress has been made over the past decades with advanced numerical techniques~\cite{Hirsch1985PRB,Lin1987PRB,White1989PRB,Gull2015PRX,Chan2017Science,Mei2026NSR,Jin2026arXiv}, including the density-matrix renormalization group (DMRG)~\cite{White2012Review,Jiang2020PRRHubbard,Jiang2024PRBHubbard,Jiang2019Science,Jiang2026npjQM}, higher-dimensional tensor networks~ \cite{Liu2025PRL,Delft2025PRL,Li2023PRLTensorHubbard},  quantum Monte Carlo (QMC)~\cite{Zhang2024ScienceHubbard,He2023PRX,He2026PRB,Huang2017Science,Huang2018npjQM,Huang2019Science,Qin2016PRB} and neural-network quantum states (NQS)~\cite{Carleo2017NQS,Gu2026Transformer,Roth2025HFPS,Chen2026BackflowPEPS,Viteritti2026VariationalBias,Rende2026SBP}, the ground-state properties of the doped two-dimensional (2D) Hubbard model remain under intense debate.

\begin{figure}[t]
\centering
\includegraphics[width=0.95\linewidth]{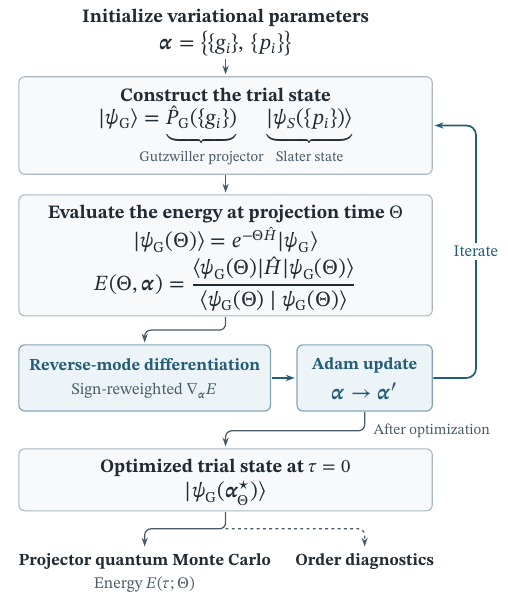}
\caption{{\bf Framework of the variational projector quantum Monte Carlo (VPQMC) method.}}
\label{fig1}
\end{figure}

QMC methods provide a powerful framework to circumvent the exponential wall of quantum many-body systems, yet their efficiency for interacting fermions is severely hampered by the notorious sign problem~\cite{li2019review,AssaadReview,Scalettar2022Science}. A standard approach to accessing unbiased ground-state properties is projector QMC (PQMC), which filters out the ground state via long imaginary-time evolution~\cite{Sorella1989EPL,AssaadReview}. In the presence of a sign problem, however, the statistical error grows exponentially with imaginary time and system size, precluding accurate simulations of large lattices~\cite{Troyer2005sign}. Although substantial efforts have been devoted to mitigating this issue~\cite{Wu2005PRB,Berg2012Science,Li2016PRL,Yu2026SASign,Li2015PRBSign,Wang2015PRL,Xiang2016PRL,Han2024arXivPfaffian,Wan2022PRBSign,Yu2026arXiv,Clark2021PRL,Ostmeyer2022PRB,Hangleiter2020SA,Berg2023PRL,Wang2026arXivsign,Zhang1995PRLCPQMC,Zhang1997PRBCPQMC}, the sign problem remains a formidable obstacle in prototypical strongly correlated systems such as the doped Hubbard model. Conversely, conventional variational Monte Carlo (VMC) is entirely free from the sign problem and strictly obeys the variational principle, but its accuracy is heavily biased by the choice of the trial wave-function ansatz~\cite{Shiba1987JPSJ,Sorella2005PRB}. Consequently, developing a general QMC framework capable of efficiently accessing the ground state of Hamiltonians with minimal and systematically controllable variational bias is highly desirable.

In this Letter, we introduce variational projector quantum Monte Carlo (VPQMC), a hybrid framework that combines VMC with PQMC. Unlike conventional PQMC initialized from a single Slater determinant, VPQMC employs a correlated trial wave function incorporating Gutzwiller projection to explicitly capture strong electronic correlations. Applying imaginary-time evolution under the target Hamiltonian systematically filters out excited-state contributions, thereby mitigating the variational bias of VMC and lowering the energy. Critically, we leverage automatic differentiation (AD) to optimize the trial wave function, enabling a relatively short imaginary-time projection to closely approach the true ground state before the sign problem becomes severe. Demonstrating VPQMC through large-scale simulations of the 2D Hubbard model at $1/8$ doping, we confirm robust filled stripe order at next-nearest-neighbor hopping $t'=0$, consistent with previous benchmarks while achieving ground-state energies among the lowest state-of-the-art estimates. Turning to $t'=-0.2$, a parameter regime relevant to hole-doped cuprates, our results reveal fluctuating $2/3$-filled stripe order in the system size $L_x = 32$, attaining the lowest ground-state energies within statistical error.

\textcolor{YinshuaiBlue}{\it Method and model:}--- In standard PQMC, the ground state is projected out from a trial Slater determinant $\lvert\psi_T\rangle$  via the imaginary-time propagator $e^{-\tau \hat{H}}$ for a sufficiently large projection time $\tau$. A well-chosen trial state can substantially shorten the projection time required for convergence, thereby reducing the computational cost. To this end, we construct a correlated many-body trial wave function in the framework of VPQMC, $\lvert\psi_{\mathrm{G}}\rangle = \hat{P}_{\mathrm{G}}\lvert\psi_S\rangle$. Here, $\lvert\psi_S\rangle$ is a general Slater determinant obtained as the ground state of a quadratic Hamiltonian $\hat{H}_M(\{p_i\})$, where $\{p_i\}$ denotes a set of variational parameters characterizing the single-particle reference state. The Gutzwiller projector, $\hat{P}_{\mathrm{G}} = \exp\!\left[-\sum_i g_i \hat{n}_{i\uparrow}\hat{n}_{i\downarrow}\right]$, introduces correlation effects beyond the single-particle picture through the parameters $\{g_i\}$. More generally, $\hat{P}_{\mathrm{G}}$ can be extended beyond the purely on-site form to incorporate nonlocal correlation factors. 

In VMC, the variational parameters are optimized to minimize the energy of the trial wave function. A seemingly natural strategy would therefore be to initialize the imaginary-time projection from this optimal, lowest-energy VMC state~\cite{Sorella2023VAFQMC,Chang2024PRB}. However, under imaginary-time evolution, the lowest-energy initial state does not necessarily converge to the ground state in the shortest time as demonstrated by the imaginary-time Mpemba effect (ITME)~\cite{Chang2026PRLITME,Yuan2026arXivITME,Wang2026PRBITME,Ning2026arXivITME,Zhang2025ReviewMpemba}, where a higher-energy initial state can relax faster. Consequently, rather than relying on standard VMC pre-optimization, we directly optimize the variational parameters $\boldsymbol{\alpha} = \{ \{ g_i\},\{ p_i\}\}$ by minimizing the  energy after a finite imaginary-time evolution $\tau$:
\begin{equation}
E(\tau,\boldsymbol{\alpha})=
\frac{\langle\psi_{\mathrm{G}}(\tau)|\hat{H}|\psi_{\mathrm{G}}(\tau)\rangle}
{\langle\psi_{\mathrm{G}}(\tau)|\psi_{\mathrm{G}}(\tau)\rangle},
\label{projected_energy}
\end{equation}
where $\lvert\psi_{\mathrm{G}}(\tau)\rangle = e^{-\tau \hat{H}}\lvert\psi_{\mathrm{G}}\rangle$ denotes the imaginary-time-evolved trial state. Because the correlated many-body trial wave function $\lvert\psi_{\mathrm{G}}\rangle$ is directly optimized to accelerate imaginary-time relaxation, $\lvert\psi_{\mathrm{G}}(\tau)\rangle$ closely approaches the ground state of the target Hamiltonian $
\hat{H}$ even at relatively small $\tau$, thereby keeping the sign problem tractable. In practice, both the imaginary-time propagator $e^{-\tau \hat{H}}$ and the Gutzwiller projector $\hat{P}_{\mathrm{G}}$ are decomposed via the standard Hubbard-Stratonovich transformation in PQMC, as detailed in Sec.~I of the Supplemental Material (SM).

\begin{figure}[t]
\centering
\includegraphics[width=0.95\linewidth]{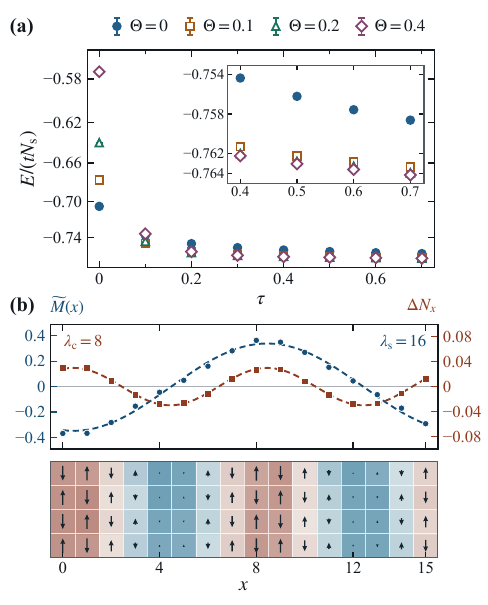}
\caption{{\bf Results of $16\times 4$ Hubbard model with $t'=0.0$.} \textbf{(a)} The results of energy versus evolved imaginary time for different initial states optimized for the energy at different imaginary time $\Theta$ via AD. \textbf{(b)} The lower panel shows the real-space distribution of local magnetization $M_i$ and local density modulation $\Delta N_i$. The upper panel shows the corresponding
transverse averages along $y$: the staggered magnetization
$\widetilde{M}(x)=L_y^{-1}\sum_y(-1)^{x+y}M_{x,y}$ (left axis)
and the charge modulation
$\Delta N_x=L_y^{-1}\sum_y\Delta N_{x,y}$ (right axis), where $M_i=\langle\hat{n}_{i\uparrow}-\hat{n}_{i\downarrow}\rangle$
and $\Delta N_i=\langle\hat{n}_i\rangle-\bar{n}$.}
\label{fig2}
\end{figure}

\begin{figure*}[htbp]
    \centering
    \includegraphics[width=\textwidth]{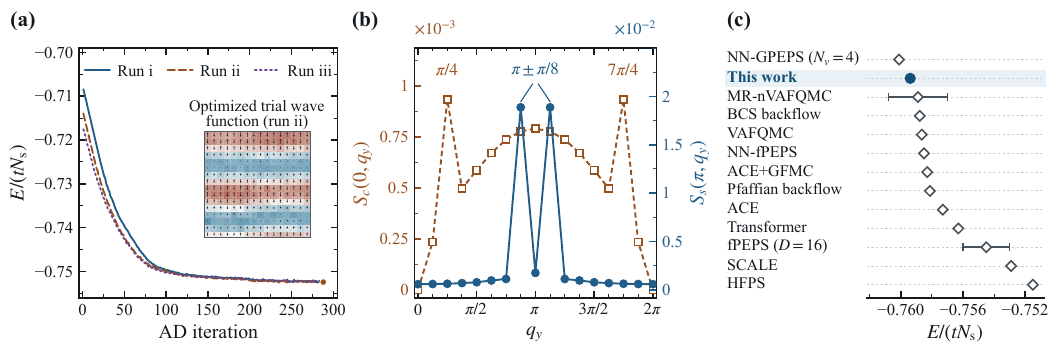}
    \caption{
        \textbf{Results for the $16\times16$ Hubbard model at
        $U/t=8$, $t'/t=0$.}
        (a) AD optimization trajectories for three independent random
        initializations at $\Theta=0.20$. The inset shows the local
        magnetization $M_i$ (arrows) and charge modulation $\Delta N_i$
        (colors) of the optimized trial wave function from Run~ii
        at $\tau=0$.
        (b) Charge and spin structure factors $S_c(0,q_y)$ and
        $S_s(\pi,q_y)$ after projecting to
        $\tau=0.50$.
        (c) Energy per site for the same system. Our result
        (filled circle) uses 
        $\tau=0.65$. Literature benchmarks include
        NN-GPEPS ($N_v=4$)~\cite{Chi2026NNGPEPS},
        MR-nVAFQMC~\cite{Shang2026MRnVAFQMC},
        VAFQMC~\cite{Sorella2023VAFQMC,Wu2024VAFQMC},
        BCS backflow, Pfaffian backflow and NN-fPEPS and 
        fPEPS ($D=16$)~\cite{Chen2026BackflowPEPS},
        ACE, ACE+GFMC, and SCALE~\cite{Gu2026ACESCALE},
        Transformer backflow~\cite{Gu2026Transformer},
        and HFPS~\cite{Roth2025HFPS}.
    }
    \label{fig3}
\end{figure*}

To efficiently optimize the projected energy of the imaginary-time-evolved state in Eq.~(\ref{projected_energy}) with respect to a large set of variational parameters $\boldsymbol{\alpha}$, we employ reverse-mode AD~\cite{ADpaper,Liao2019PRX,Zhang2023ADMC} to compute the energy gradients and update them using the Adam optimizer~\cite{Kingma2015Adam}. The overall AD-assisted VPQMC workflow is illustrated in Fig.~\ref{fig1}, and technical details of the gradient evaluation and AD implementation are provided in Sec.~II of the SM.

We apply VPQMC to the repulsive 2D Hubbard model,
\begin{equation}
\hat{H} = -\sum_{i<j,\sigma} t_{ij}
\left(\hat{c}_{i\sigma}^{\dagger}\hat{c}_{j\sigma}+\mathrm{H.c.}\right)
+ U\sum_i \hat{n}_{i\uparrow}\hat{n}_{i\downarrow},
\label{eq:hubbard}
\end{equation}
where $\hat{c}_{i\sigma}^\dagger$ creates a spin-$\sigma$ fermion at site $i$, $\hat{n}_{i\sigma}=\hat{c}_{i\sigma}^\dagger\hat{c}_{i\sigma}$, and $t_{ij}$ takes values $t$ and $t'$ on nearest-neighbor (NN) and next-nearest-neighbor (NNN) bonds, respectively. Measuring energy in units of $t$ with on-site repulsion $U/t=8$, we study $t'/t=0$ and $-0.2$ at fixed hole doping $\delta=1-N_{\mathrm{e}}/N_{\mathrm{s}}=1/8$ ($N_{\mathrm{e}}$ electrons on $N_{\mathrm{s}}$ sites).

To capture competing orders in the doped Hubbard model, we construct the Slater determinant $\lvert\psi_{\mathrm{S}}\rangle$ as the ground state of the quadratic mean-field Hamiltonian
\begin{equation}
\hat{H}_{\mathrm{M}}=\hat{H}_0
+\sum_i \rho_i(\hat{n}_{i\uparrow}+\hat{n}_{i\downarrow})
+\sum_i m_i(\hat{n}_{i\uparrow}-\hat{n}_{i\downarrow}),
\label{eq:HM}
\end{equation}
where $\hat{H}_0$ denotes the hopping term in Eq.~(\ref{eq:hubbard}), while $\rho_i$ and $m_i$ represent site-dependent charge and spin fields, respectively. Together with the Gutzwiller parameters $\{g_i\}$, the single-particle parameters $\{p_i\}=\{m_i,\rho_i\}$ are jointly optimized via AD. 

To quantify spin and charge ordering, we evaluate the equal-time structure factors
\begin{equation}
\begin{aligned}
S_s(\mathbf{q}) &=
\frac{1}{N_{\mathrm s}^2}\sum_{i,j}
e^{i\mathbf{q}\cdot(\mathbf{r}_i-\mathbf{r}_j)}
\langle \hat{S}_i^z\hat{S}_j^z\rangle,\\
S_c(\mathbf{q}) &=
\frac{1}{N_{\mathrm s}^2}\sum_{i,j}
e^{i\mathbf{q}\cdot(\mathbf{r}_i-\mathbf{r}_j)}
\langle(\hat{n}_i-\bar n)(\hat{n}_j-\bar n)\rangle,
\end{aligned}
\label{eq:sf}
\end{equation}
where $\hat{S}_i^z=(\hat{n}_{i\uparrow}-\hat{n}_{i\downarrow})/2$, $\hat{n}_i=\hat{n}_{i\uparrow}+\hat{n}_{i\downarrow}$, and $\bar n=N_{\mathrm e}/N_{\mathrm s}=7/8$.

\begin{figure*}[htbp]
    \centering   
    \includegraphics[width=\linewidth]{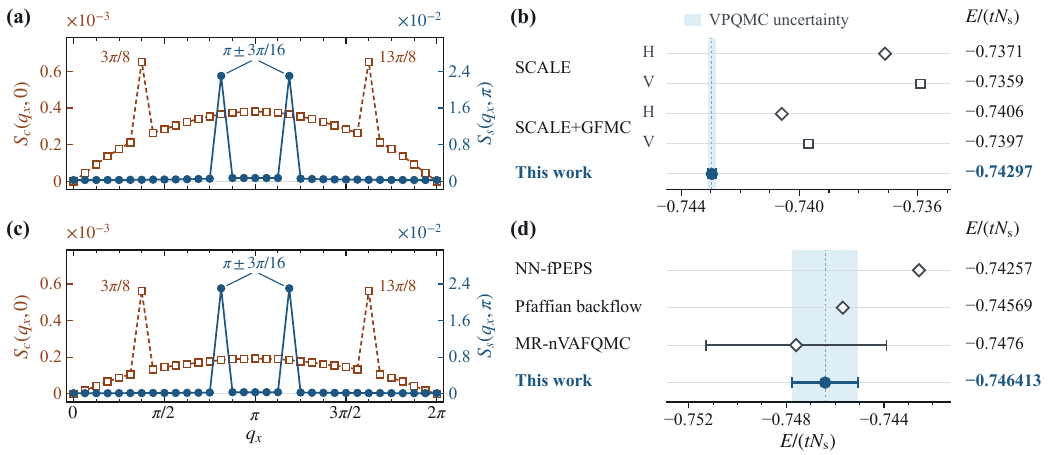}
\caption{
    \textbf{Stripe order and energy benchmarks for the Hubbard model at
    $t'/t=-0.2$ and $\delta=1/8$.}
    \textbf{(a,c)} Charge and spin structure factors $S_c(q_x,0)$
    (orange squares, left axis) and $S_s(q_x,\pi)$
    (blue circles, right axis) for the $32\times16$ and $32\times32$
    lattices, respectively. The charge peaks at $q_x=\pm3\pi/8$
    (modulo $2\pi$) and spin peaks at $q_x=\pi\pm3\pi/16$
    correspond to charge and spin periods of $16a_0/3$ and $32a_0/3$,
    respectively, consistent with $2/3$-filled stripes.
    \textbf{(b)} Energy per site on the $32\times16$ lattice compared
    with SCALE and SCALE+GFMC results~\cite{Gu2026ACESCALE}.
    H and V denote horizontal and vertical stripes, respectively.
    \textbf{(d)} Energy per site on the $32\times32$ lattice compared
    with NN-fPEPS and Pfaffian backflow~\cite{Chen2026BackflowPEPS}
    and MR-nVAFQMC~\cite{Shang2026MRnVAFQMC}.
    Filled blue circles in (b) and (d) denote the VPQMC results.
 }
    \label{fig4}
\end{figure*}

\textcolor{YinshuaiBlue}{\it Results of Hubbard model with $t'=0$:}--- To demonstrate the VPQMC scheme, we first benchmark the Hubbard model with $t'=0$ on a relatively small $16\times 4$ lattice at doping $\delta=1/8$. Systems of this size have been extensively studied using diverse numerical approaches, firmly establishing a filled stripe order in the ground state~\cite{Chan2017Science,Jiang2019Science,Jiang2020PRRHubbard}. We optimize the variational parameters by minimizing the energy of the imaginary-time-evolved state $\lvert\psi_{\mathrm{G}}(\Theta)\rangle = e^{-\Theta \hat{H}}\lvert\psi_{\mathrm{G}}\rangle$ at various target projection times $\Theta$. Using each optimized trial state $\lvert\psi_{\mathrm{G}}(\boldsymbol{\alpha}^{\star}_{\Theta})\rangle$ as the initial state at $\tau=0$, we monitor the energy throughout the subsequent imaginary-time evolution $\tau$, as shown in Fig.~\ref{fig2}(a). Although an initial state optimized at larger $\Theta$ starts with a higher energy at $\tau=0$, it approaches the ground state faster than the $\Theta=0$ state, exhibiting an ITME manifested by a crossing of the energy curves. Thus, our AD-enabled optimization of imaginary-time-evolved states significantly accelerates ground-state convergence compared with conventional PQMC. 

Furthermore, the charge and spin patterns in Fig.~\ref{fig2}(b) reveal a filled stripe order with a spin periodicity of $16 a_0$ and a charge periodicity of $8 a_0$, in agreement with previous studies. Crucially, unlike many variational approaches where challenging optimization landscapes often cause trapping in local minima and thus necessitate physically informed initializations, VPQMC requires no prior knowledge of the target phase. Notably, the results in Fig.~\ref{fig2}(b) are obtained from completely random initial parameters, and independent runs starting from distinct random initializations consistently converge to the same ground-state stripe order. Consequently, VPQMC establishes a robust, initialization-agnostic variational framework free from prior physical assumptions.

Next, we turn to a larger $16\times 16$ lattice with periodic boundary conditions (PBCs) at $\delta=1/8$, a regime beyond the practical reach of quasi-one-dimensional methods such as DMRG. First, we optimize the variational parameters $\{\mathbf{m},\boldsymbol{\rho},\mathbf{g}\}$ at a target projection time $\Theta = 0.2 $. As shown in Fig.~\ref{fig3}(a), AD optimization significantly lowers the projected energy across distinct random parameter initializations. Subsequent imaginary-time evolution of the optimized trial wave function demonstrates rapid energy convergence toward the ground state. Figure~\ref{fig3}(b) presents the converged charge and spin structure factors, which exhibit pronounced peaks at $\vec{Q}_c = (0,\pm\frac{\pi}{4})$ for charge order and $\vec{Q}_s = (\pi,\pi \pm \frac{\pi}{8})$ for spin order, demonstrating a robust filled stripe order. Moreover, the real-space charge fluctuation $\Delta N_i$ and spin $M_i$ distributions further corroborate this stripe pattern. Our observation is consistent with recent studies of the $16\times 16$ Hubbard model at $t'=0$ using other sophisticated numerical approaches, including PEPS and NQS~\cite{Gu2026Transformer,Roth2025HFPS,Chi2026NNGPEPS}.

To further demonstrate the capability of VPQMC, we compare its converged ground-state energy against existing state-of-the-art benchmarks. As shown in Fig.~\ref{fig3}(c), for the $16\times 16$ Hubbard model at $t'=0$, VPQMC achieves an energy with negligible statistical error bars that is lower than nearly all leading results across NQS, tensor-network, backflow, and variational QMC approaches~\cite{Shang2026MRnVAFQMC,Sorella2023VAFQMC,Wu2024VAFQMC,Chen2026BackflowPEPS,Gu2026ACESCALE,Gu2026Transformer,Roth2025HFPS}, remaining closely competitive with the concurrently reported NN-GPEPS result~\cite{Chi2026NNGPEPS}. Notably, this high accuracy is attained using a simple, physically transparent Gutzwiller-projected ansatz with very few trainable parameters---free of deep neural-network architectures or biased initialization---and can be systematically improved by extending the projection time $\tau$. While a recent similar variational approach is designed to enhance expressibility and detect orders~\cite{Levy2024PRR}, it relies on optimizing heavily parameterized effective propagators rather than true physical evolution, leaving noticeable energy discrepancies at strong coupling ($U/t=8$). Collectively, our benchmarks underscore the efficiency and robustness of VPQMC, establishing it as a powerful addition to the numerical toolbox for strongly correlated quantum systems.

\textcolor{YinshuaiBlue}{\it  Stripe order in the Hubbard model with $t'=-0.2$:}--- Compared with the doped Hubbard model with only NN hopping, the inclusion of NNN hopping $t'$, which captures the parameter regime relevant to hole-doped cuprates, renders the ground-state physics far more intensely debated and less understood. In particular, whether robust stripe order persists and which stripe pattern is favored remain elusive. Here, we employ VPQMC to investigate the Hubbard model at $t'=-0.2$ and doping $\delta = 1/8$, uncovering competing stripe orders. 

Previous studies in this regime indicate that the dominant stripe pattern
is strongly sensitive to system size~\cite{Zhang2024ScienceHubbard,Gu2026Transformer},
likely due to pronounced stripe fluctuations and the commensurability
requirement between the lattice dimensions and stripe periodicity.
To accommodate competing stripe periodicities on a sufficiently large lattice, we fix $L_x=32$ and vary $L_y$. As shown in Fig.~\ref{fig4}, for both $L_y = 16$ and $32$, VPQMC reveals a dominant $2/3$-filled stripe order, corresponding to a charge periodicity of $\frac{16}{3}a_0$ and a spin periodicity of $\frac{32}{3}a_0$. Accordingly, the charge and spin structure factors exhibit pronounced peaks at momenta $\vec{Q}_c = (\pm \frac{3\pi}{8},0)$ and $\vec{Q}_s = (\pi \pm \frac{3\pi}{16}, \pi)$, respectively, further corroborating this $2/3$-filled stripe phase. Consistent stripe behavior is also observed for $L_y=8$ (see Fig.~S9 in Sec.~V of the~SM).

The $2/3$-filled stripe order observed in our $L_x = 32$ systems is consistent with previous CPQMC studies~\cite{Zhang2024ScienceHubbard}. However, those earlier calculations were restricted to narrow cylinders with $L_x \gg L_y$. Here, we establish this order on a $32\times 32$ square geometry with PBCs, which closely approaches the 2D thermodynamic limit with reduced finite-size effects. By contrast, several other recent large-scale variational calculations, including NQS studies, have reported a half-filled stripe as the dominant order of the $1/8$-doped Hubbard model at $t'=-0.2$~\cite{Roth2025HFPS,Gu2026Transformer,Chen2026BackflowPEPS,Shang2026MRnVAFQMC}. To resolve this discrepancy, we compare our variational energies against
existing state-of-the-art benchmarks in Figs.~\ref{fig4}(b) and
\ref{fig4}(d). On the $32\times 16$ lattice [Fig.~\ref{fig4}(b)], VPQMC
achieves an energy substantially lower than previous NQS results~\cite{Gu2026ACESCALE}. On the $32\times 32$ square lattice
[Fig.~\ref{fig4}(d)], VPQMC yields an energy below those of NN-fPEPS
and Pfaffian backflow~\cite{Chen2026BackflowPEPS}, and agrees within
statistical uncertainty with the concurrently reported MR-nVAFQMC
result~\cite{Shang2026MRnVAFQMC}, exhibiting a slightly higher mean value
alongside a smaller error bar.
Moreover, even when initializing the AD
optimization directly from a half-filled stripe pattern on the $16\times16$ lattice, the state
spontaneously relaxes into an incommensurate stripe pattern close to that of a $2/3$-filled stripe during optimization,
providing further evidence for the robustness of the
$2/3$-filled stripe phase in the $L_x=32$ systems (see Fig.~S6 in Sec.~V of the~SM).

\textcolor{YinshuaiBlue}{\it Discussions and conclusions:}--- In summary, we have developed the VPQMC framework, providing an efficient, accurate, and initialization-agnostic computational tool for simulating strongly correlated electronic models. Applied to the $1/8$-doped 2D Hubbard model, VPQMC confirms filled stripes at $t'=0$ on lattices up to $16\times 16$, achieving ground-state energies comparable to or lower than those of leading NQS and PEPS methods. At $t'=-0.2$, our simulations extending up to a $32\times 32$ square lattice under PBCs demonstrate that a $2/3$-filled stripe is the dominant order while yielding state-of-the-art energies. Although the ultimate stripe behavior in the thermodynamic limit remains open, seamlessly bridging narrow DMRG-accessible ladders and genuine 2D geometries ($L=32$) clarifies the dimensional crossover of stripe orders in the cuprate-relevant regime and sets stringent benchmarks for correlated phases. Together, these results provide crucial insight into competing stripe orders in the doped Hubbard model and establish VPQMC as a versatile paradigm for tackling quantum many-body systems plagued by severe sign problems and rugged optimization landscapes.

Looking ahead, the VPQMC architecture readily generalizes to incorporate long-range Gutzwiller-Jastrow projectors and superconducting pairing via a Nambu-space extension of the reference Hamiltonian.  Treating pairing, charge, and spin degrees of freedom on an equal footing within a unified, initialization-agnostic ansatz opens a direct avenue to resolving the interplay between possible $d$-wave superconductivity and intertwined orders such as stripes in the doped Hubbard model~\cite{Wu2026arXivstripe,Zhang2026PRLstripe,Zhang2026arXivstripe,Jiang2022PNAS,Rende2026SBP,Wang2025SBSSH,Zhang2024ScienceHubbard}. More broadly,  this work charts a new computational pathway toward unraveling high-$T_c$ superconductivity in cuprates and tackling long-standing grand challenges in strongly correlated quantum matter.

\textcolor{YinshuaiBlue}{\it Acknowledgments}--- We sincerely thank the helpful discussions with Kun Jiang, Huike Jin, Mingpu Qin and Yantao Wu. S.-H.S., C.Z. and Z.-X.L. are supported by the National Natural Science Foundation of China under Grant Nos. 12347107 and 12474146, and Beijing Natural Science Foundation under Grant No. JR25007.  S.-X.Z. was supported by the National Natural Science Foundation of China (No. 12574546), and the Chinese Academy of Sciences (No. XDB1680201 and No. YSBR-150). Z.-X.L. is supported by the New Cornerstone Investigator Program.

\makeatletter
\apptocmd{\thebibliography}{%
    \interlinepenalty=10000
    \setlength{\itemsep}{0pt plus 1.75pt}%
    \addtolength{\baselineskip}{-0.35pt}%
}{}{}
\makeatother
\bibliography{ref}
\end{document}


\pdfbookmark[0]{Supplemental Material}{supplement}
\clubpenalty=10000
\widowpenalty=10000
\displaywidowpenalty=10000
\brokenpenalty=5000
\raggedbottom

\begin{center}
  {\small\scshape Supplemental Material for\par}
  \vspace{4pt}
  {\large\bfseries Differentiable Variational Projector Quantum Monte Carlo:\\[2pt]
  Accurate Simulation of the Hubbard Model\par}
\end{center}

\setcounter{equation}{0}
\renewcommand{\theequation}{S\arabic{equation}}
\setcounter{figure}{0}
\renewcommand{\thefigure}{S\arabic{figure}}
\setcounter{table}{0}
\renewcommand{\thetable}{S\arabic{table}}

\section{Section~I.~Projector Quantum Monte Carlo with a Gutzwiller Factor}
\label{sec:sm_pqmc}

In variational projector quantum Monte Carlo (VPQMC), we construct the correlated trial wave function $\lvert\psi_{\mathrm{G}}\rangle=\hat{P}_{\mathrm{G}}\lvert\psi_S\rangle$ by applying the Gutzwiller projector to a reference state $\lvert\psi_S\rangle$ represented by a single Slater determinant.
The Gutzwiller factor $\hat{P}_{\mathrm{G}}=\exp[-\sum_i g_i\hat{n}_{i\uparrow}\hat{n}_{i\downarrow}]$ suppresses double occupancy in the trial state and can accelerate energy convergence under projection.

The expectation value of an observable $\hat{O}$ in the imaginary-time-evolved state $\lvert\psi_{\mathrm{G}}(\tau)\rangle=e^{-\tau\hat{H}}\lvert\psi_{\mathrm{G}}\rangle$ is
\begin{equation}
\langle\hat{O}\rangle_{\tau}
=\frac{\langle\psi_{\mathrm{G}}(\tau)\rvert\hat{O}\lvert\psi_{\mathrm{G}}(\tau)\rangle}
{\langle\psi_{\mathrm{G}}(\tau)\mid\psi_{\mathrm{G}}(\tau)\rangle}
=\frac{\langle\psi_S\rvert \hat{P}_{\mathrm{G}}e^{-\tau\hat{H}}\,
\hat{O}\,e^{-\tau\hat{H}}\hat{P}_{\mathrm{G}}\lvert\psi_S\rangle}
{\langle\psi_S\rvert \hat{P}_{\mathrm{G}}e^{-2\tau\hat{H}}
\hat{P}_{\mathrm{G}}\lvert\psi_S\rangle}.
\label{eq:sm_projected_observable}
\end{equation}
Here $\tau$ is the projection time.
Following the determinant formulation of projector quantum Monte Carlo (PQMC)~\cite{AssaadReview}, we divide the total projection interval into $L_{\tau}$ slices of width $\Delta\tau$, so that the denominator of \Eq{eq:sm_projected_observable} becomes
\begin{equation}
Z
=\langle\psi_S\rvert\hat{P}_{\mathrm{G}}e^{-2\tau\hat{H}}
\hat{P}_{\mathrm{G}}\lvert\psi_S\rangle
=\langle\psi_S\rvert\hat{P}_{\mathrm{G}}
\bigl(e^{-\Delta\tau\hat{H}}\bigr)^{L_{\tau}}
\hat{P}_{\mathrm{G}}\lvert\psi_S\rangle,
\qquad L_{\tau}\Delta\tau=2\tau.
\label{eq:sm_pqmc_discretization}
\end{equation}
We take $L_{\tau}$ even and insert the observable at the midpoint $m=L_{\tau}/2$.
Writing $\hat{H}=\hat{H}_0+\hat{V}$ for the hopping and on-site interaction terms in \Eq{eq:hubbard}, we first apply the symmetric second-order Trotter decomposition on each time slice,
\begin{equation}
e^{-\Delta\tau\hat{H}}
=e^{-\Delta\tau\hat{H}_0/2}
e^{-\Delta\tau\hat{V}}
e^{-\Delta\tau\hat{H}_0/2}
+\mathcal{O}\bigl((\Delta\tau)^3\bigr).
\label{eq:sm_pqmc_trotter}
\end{equation}
The resulting error in the denominator $Z$ is of order $(\Delta\tau)^2$.

We then decouple the on-site interaction on each slice using the discrete spin Hubbard--Stratonovich (HS) transformation. For a dimensionless coupling $a\geq0$, the identity is
\begin{equation}
e^{-a\hat{n}_{i\uparrow}\hat{n}_{i\downarrow}}
=\frac{1}{2}\sum_{s=\pm1}
e^{-\frac{a}{2}(\hat{n}_{i\uparrow}+\hat{n}_{i\downarrow})
+\lambda(a)s(\hat{n}_{i\uparrow}-\hat{n}_{i\downarrow})},
\qquad \cosh\lambda(a)=e^{a/2},\quad \lambda(a)\geq0.
\label{eq:sm_pqmc_hs}
\end{equation}
We use $a=\Delta\tau U_i$ on the bulk slices, with $U_i=U$ in the model studied here, and $a=g_i$ for the Gutzwiller factors at both ends of the projection interval. A configuration $\mathbf{s}$ thus consists of the bulk fields $s_{i\ell}$ ($\ell=1,\ldots,L_{\tau}$) and two independent sets of boundary fields $s_i^{<}$ and $s_i^{>}$.

After the HS transformation, the propagators are one-body operators for each configuration $\mathbf{s}$. Let $\mathbf{H}_0$ be the hopping matrix and $\sigma=+1$ ($-1$) denote spin up (down). The bulk propagator $\mathbf{B}_{\ell\sigma}$ and the boundary factors $\mathbf{D}_{\mathrm{G},\sigma}^{\xi}$ in the single-particle basis are
\begin{equation}
\begin{aligned}
\mathbf{B}_{\ell\sigma}
&=e^{-\Delta\tau\mathbf{H}_0/2}
\operatorname{diag}_{i}\!\left(e^{-\Delta\tau U_i/2+\sigma\lambda(\Delta\tau U_i)s_{i\ell}}\right)
e^{-\Delta\tau\mathbf{H}_0/2},\\
\mathbf{D}_{\mathrm{G},\sigma}^{\xi}
&=\operatorname{diag}_{i}\!\left(e^{-g_i/2+\sigma\lambda(g_i)s_i^\xi}\right),
\qquad \xi\in\{<,>\}.
\end{aligned}
\label{eq:sm_pqmc_matrices}
\end{equation}
For fixed $\mathbf{s}$, applying the Gutzwiller boundary factors
to $\langle\psi_S\rvert$ and $\lvert\psi_S\rangle$, followed by
imaginary-time propagation to the midpoint $m$, yields the left and right many-body states
$\langle\psi_{\mathbf{s}}^L\rvert$ and $\lvert\psi_{\mathbf{s}}^R\rangle$,
respectively. One-body propagation preserves their Slater determinant
form. The spin-$\sigma$ orbital matrices and the corresponding many-body states are
\begin{equation}
\begin{aligned}
\mathbf{U}^{<}_{\mathbf{s},\sigma}
&=\boldsymbol{\Phi}_\sigma^\dagger
  \mathbf{D}_{\mathrm{G},\sigma}^{<}
  \mathbf{B}_{L_\tau,\sigma}\cdots\mathbf{B}_{m+1,\sigma},
&\qquad
\langle\psi_{\mathbf{s}}^{L}\rvert
&=\langle\psi_S\rvert\hat{D}_{\mathrm{G}}^{<}
  \hat{B}_{L_\tau}\cdots\hat{B}_{m+1},\\
\mathbf{U}^{>}_{\mathbf{s},\sigma}
&=\mathbf{B}_{m\sigma}\cdots\mathbf{B}_{1\sigma}
  \mathbf{D}_{\mathrm{G},\sigma}^{>}\boldsymbol{\Phi}_\sigma,
&\qquad
\lvert\psi_{\mathbf{s}}^{R}\rangle
&=\hat{B}_m\cdots\hat{B}_1
  \hat{D}_{\mathrm{G}}^{>}\lvert\psi_S\rangle.
\end{aligned}
\label{eq:sm_pqmc_left_right}
\end{equation}
Here $\hat{D}_{\mathrm{G}}^\xi$ and $\hat{B}_\ell$ are the one-body
operators whose matrices are given in \Eq{eq:sm_pqmc_matrices}.
The columns of the $N_{\mathrm{s}}\times N_\sigma$ matrix
$\boldsymbol{\Phi}_\sigma$ are the occupied spin-$\sigma$ orbitals
of $\lvert\psi_S\rangle$.
The overlap of the two states factorizes over spin sectors, giving
\begin{equation}
Z=\sum_{\mathbf{s}} W_{\mathbf{s}},\qquad
W_{\mathbf{s}}
=C\langle\psi_{\mathbf{s}}^{L}\mid\psi_{\mathbf{s}}^{R}\rangle
=C\prod_{\sigma=\uparrow,\downarrow}
\det\!\left(\mathbf{U}^{<}_{\mathbf{s},\sigma}
            \mathbf{U}^{>}_{\mathbf{s},\sigma}\right),
\label{eq:sm_pqmc_weight}
\end{equation}
where $C$ is the field-independent prefactor.

In the auxiliary-field representation, \Eq{eq:sm_projected_observable}
can be written as
\begin{equation}
\langle\hat{O}\rangle_{\tau}
=\frac{\sum_{\mathbf{s}}W_{\mathbf{s}}O_{\mathbf{s}}}
{\sum_{\mathbf{s}}W_{\mathbf{s}}},
\qquad
O_{\mathbf{s}}
=\frac{\langle\psi_{\mathbf{s}}^{L}\rvert\hat{O}
\lvert\psi_{\mathbf{s}}^{R}\rangle}
{\langle\psi_{\mathbf{s}}^{L}\mid\psi_{\mathbf{s}}^{R}\rangle}.
\label{eq:sm_pqmc_observable}
\end{equation}
If all weights $W_{\mathbf{s}}$ are nonnegative, a Markov chain can sample configurations directly with probability proportional to $W_{\mathbf{s}}$. When negative weights occur, we write
\begin{equation}
\begin{aligned}
\langle\hat{O}\rangle_{\tau}
&=\frac{\sum_{\mathbf{s}}\,\left(\dfrac{W_{\mathbf{s}}}{\lvert W_{\mathbf{s}}\rvert}\right)\,\lvert W_{\mathbf{s}}\rvert\,O_{\mathbf{s}}}
{\sum_{\mathbf{s}}\,\left(\dfrac{W_{\mathbf{s}}}{\lvert W_{\mathbf{s}}\rvert}\right)\,\lvert W_{\mathbf{s}}\rvert} \\[6pt]
&=\frac{\langle (\operatorname{sgn} W_{\mathbf{s}})\,O_{\mathbf{s}}\rangle_{\lvert W\rvert}}
{\langle \operatorname{sgn} W_{\mathbf{s}}\rangle_{\lvert W\rvert}}.
\end{aligned}
\label{eq:sm_pqmc_sign_reweighting}
\end{equation}
The sums run over configurations with nonzero weight, and $\langle\cdot\rangle_{\lvert W\rvert}$ denotes an average over configurations sampled with probability proportional to $\lvert W_{\mathbf{s}}\rvert$. In the presence of a fermion sign problem, cancellations between positive and negative weights typically cause the average sign to decay exponentially with both system size and projection time. The number of independent samples required to resolve a small average sign at fixed relative precision scales as the inverse square of the average sign, limiting the projection times accessible in practice.

Taking $\hat{O}=\hat{c}_{i\sigma}\hat{c}_{j\sigma}^{\dagger}$ defines the equal-time Green's function $(\mathbf{G}_{\mathbf{s},\sigma})_{ij}$ through $O_{\mathbf{s}}$. In terms of the propagated orbitals,
\begin{equation}
\mathbf{G}_{\mathbf{s},\sigma}
=\mathbf{1}-\mathbf{U}^{>}_{\mathbf{s},\sigma}
\bigl(\mathbf{U}^{<}_{\mathbf{s},\sigma}\mathbf{U}^{>}_{\mathbf{s},\sigma}\bigr)^{-1}
\mathbf{U}^{<}_{\mathbf{s},\sigma}.
\label{eq:sm_pqmc_green}
\end{equation}
For a fixed auxiliary-field configuration, Wick's theorem reduces equal-time observables to contractions of this Green's function.

During the Monte Carlo sweeps, we maintain and update the inverse overlap matrix $\mathbf{A}^{-1}$ in each spin sector, where $\mathbf{A}=\mathbf{U}^{<}\mathbf{U}^{>}$ is the overlap matrix at the current time slice. For a single local flip with overlap correction $\mathbf{u}\mathbf{v}'$ (primes denote transposes), the Sherman--Morrison formula gives
\begin{equation}
\bigl(\mathbf{A}+\mathbf{u}\mathbf{v}'\bigr)^{-1}
=\mathbf{A}^{-1}-\mathbf{A}^{-1}\mathbf{u}
\bigl(1+\mathbf{v}'\mathbf{A}^{-1}\mathbf{u}\bigr)^{-1}
\mathbf{v}'\mathbf{A}^{-1}.
\label{eq:sm_pqmc_single_update}
\end{equation}
To accelerate sequential local updates, we group the corrections from $k$ accepted flips into a rank-$k$ delayed update $\mathbf{U}\mathbf{V}'$ using the Sherman--Morrison--Woodbury formula~\cite{McDaniel2017DelayUpdate},
\begin{equation}
\bigl(\mathbf{A}+\mathbf{U}\mathbf{V}'\bigr)^{-1}
=\mathbf{A}^{-1}-\mathbf{A}^{-1}\mathbf{U}
\bigl(\mathbf{I}_k+\mathbf{V}'\mathbf{A}^{-1}\mathbf{U}\bigr)^{-1}
\mathbf{V}'\mathbf{A}^{-1}.
\label{eq:sm_pqmc_delayed_update}
\end{equation}
\clearpage
\section{Section~II.~Projected Energy Gradient and Automatic Differentiation}
\label{sec:sm_energy_gradient}

Let $\boldsymbol{\alpha}$ collect all independent variational parameters specifying the fields $g_i$, $m_i$, and $\rho_i$ mainly used in this work. Taking $\hat{O}=\hat{H}$ in \Eq{eq:sm_pqmc_sign_reweighting}, we obtain the projected energy $E(\tau,\boldsymbol{\alpha})$ as the sign-reweighted average of the local energies $E_{\mathbf{s}}$ measured for each configuration. In the first stage of our method, we optimize the variational parameters $\boldsymbol{\alpha}$ to minimize $E(\Theta,\boldsymbol{\alpha})$ at a fixed projection time $\tau=\Theta$. This optimization requires evaluating the energy gradient $\nabla_{\boldsymbol{\alpha}}E(\Theta,\boldsymbol{\alpha})$. We start from the naive expression for the projected energy,
\begin{equation}
E(\Theta,\boldsymbol{\alpha})
=\frac{\sum_{\mathbf{s}} E_{\mathbf{s}}W_{\mathbf{s}}}{\sum_{\mathbf{s}} W_{\mathbf{s}}}.
\label{eq:sm_projected_energy_sum}
\end{equation}
Differentiating with respect to $\boldsymbol{\alpha}$ gives
\begin{equation}
\nabla_{\boldsymbol{\alpha}}E(\Theta,\boldsymbol{\alpha})
=\frac{\sum_{\mathbf{s}}\Bigl[W_{\mathbf{s}}\nabla_{\boldsymbol{\alpha}}E_{\mathbf{s}}
+\bigl(E_{\mathbf{s}}-E(\Theta,\boldsymbol{\alpha})\bigr)\nabla_{\boldsymbol{\alpha}}W_{\mathbf{s}}\Bigr]}
{\sum_{\mathbf{s}}W_{\mathbf{s}}}.
\label{eq:sm_projected_energy_gradient}
\end{equation}
The first term arises from the dependence of the local energies on the variational parameters, and the second accounts for the change in projected energy due to changes in the configuration weights.

For nonzero weights, $\nabla_{\boldsymbol{\alpha}}W_{\mathbf{s}}=W_{\mathbf{s}}\nabla_{\boldsymbol{\alpha}}\ln\lvert W_{\mathbf{s}}\rvert$. Using this identity and the sign reweighting in \Eq{eq:sm_pqmc_sign_reweighting}, we rewrite the gradient in a form suitable for Monte Carlo evaluation,
\begin{equation}
\nabla_{\boldsymbol{\alpha}}E(\Theta,\boldsymbol{\alpha})
=\frac{\Bigl\langle (\operatorname{sgn}W_{\mathbf{s}})
\Bigl[\nabla_{\boldsymbol{\alpha}}E_{\mathbf{s}}
+\bigl(E_{\mathbf{s}}-E(\Theta,\boldsymbol{\alpha})\bigr)\nabla_{\boldsymbol{\alpha}}\ln\lvert W_{\mathbf{s}}\rvert\Bigr]
\Bigr\rangle_{\lvert W\rvert}}
{\langle\operatorname{sgn}W_{\mathbf{s}}\rangle_{\lvert W\rvert}}.
\label{eq:sm_projected_energy_gradient_reweighted}
\end{equation}

For each sampled configuration $\mathbf{s}$, we hold the auxiliary fields fixed and compute $\nabla_{\boldsymbol{\alpha}}E_{\mathbf{s}}$ and $\nabla_{\boldsymbol{\alpha}}\ln\lvert W_{\mathbf{s}}\rvert$ using automatic differentiation in JAX.

\begin{figure}[H]
\centering
\includegraphics[width=.92\columnwidth]{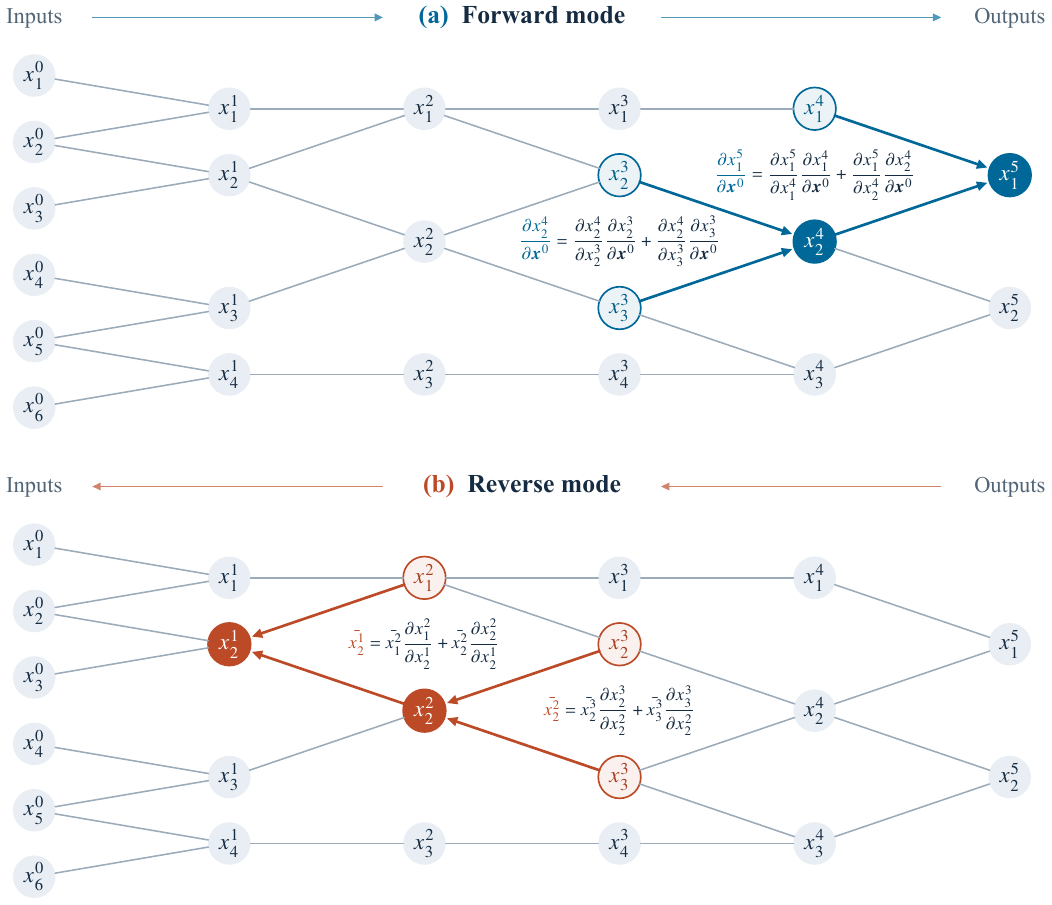}
\caption{Forward and reverse automatic differentiation on the same
computational graph. (a) Derivatives with respect to $\boldsymbol{x}^0$
propagate from parents to children. (b) For the selected output $x_1^5$,
the adjoints $\bar{x}_i^\ell=\partial x_1^5/\partial x_i^\ell$
propagate from children to parents. Each displayed sum gives the
derivative at the filled node where the two colored arrows meet.}
\label{fig:sm_ad_modes}
\end{figure}

Automatic differentiation (AD) applies the chain rule to a computational
graph in either forward or reverse mode~\cite{ADpaper}.
Let $\boldsymbol{x}^0$ and $\boldsymbol{x}^n$ denote the input and output
vectors, respectively.
In forward mode [\Fig{fig:sm_ad_modes}(a)], the derivative at a scalar node $x^i$ obeys
\begin{equation}
\frac{\partial x^i}{\partial\boldsymbol{x}^0}
=\sum_{x^j\in\operatorname{parents}(x^i)}
\frac{\partial x^i}{\partial x^j}\,
\frac{\partial x^j}{\partial\boldsymbol{x}^0}.
\label{eq:sm_forward_ad}
\end{equation}
To compute the full Jacobian $J_{ij}=\partial x_i^n/\partial x_j^0$,
standard forward-mode AD propagates one derivative per input at each
intermediate node. The cost per node thus grows linearly with the
number of inputs, making this approach expensive for large parameter sets.
In reverse mode [\Fig{fig:sm_ad_modes}(b)], we select a scalar output
$x_k^n$ and propagate the adjoints
$\bar{x}^i=\partial x_k^n/\partial x^i$ backward according to
\begin{equation}
\bar{x}^i
=\sum_{x^j\in\operatorname{children}(x^i)}
\bar{x}^j\,\frac{\partial x^j}{\partial x^i}.
\label{eq:sm_reverse_ad}
\end{equation}
Each intermediate node now carries a single adjoint, and one reverse
pass yields the gradient of $x_k^n$ with respect to all inputs. Reverse-mode AD is therefore well suited to our
calculation, which involves many variational parameters and only two
scalar outputs, $E_{\mathbf{s}}$ and $\ln\lvert W_{\mathbf{s}}\rvert$.

Given the projected-energy gradient in \Eq{eq:sm_projected_energy_gradient_reweighted}, a gradient-descent step takes the form
\begin{equation}
\delta\boldsymbol{\alpha}=-\eta\,\nabla_{\boldsymbol{\alpha}}E(\Theta,\boldsymbol{\alpha}).
\label{eq:sm_gradient_step}
\end{equation}
Here $\eta$ is the learning rate. We update $\boldsymbol{\alpha}$ with Adam~\cite{Kingma2015Adam} and enforce $\sum_i m_i=\sum_i\rho_i=0$ at each step.

\clearpage
\section{Section~III.~Effect of the Target Projection Time on the Attainable Energy}
\label{sec:sm_energy_sign}

As shown in Fig.~2(a) of the main text, optimizing the trial wave
function at a larger target projection time $\Theta$ accelerates
the convergence of the projected energy. However, the decay of
the average sign with projection time $\tau$ also depends on the
trial wave function. It is therefore instructive to compare the
projected energies attained at a fixed average sign.

For a trial wave function optimized at a fixed $\Theta$, the average sign $\langle S\rangle$ generically decays with projection time $\tau$. As a function of $\tau$, both $\langle S\rangle$ and the energy decrease, which can be tracked directly by plotting $\langle S\rangle$ versus the projected energy per site, as shown in \Fig{fig:sm_energy_sign} for various projection times $\tau$. These calculations are performed on the $16\times 4$ Hubbard model at $U/t=8$, $t'=0$, and $1/8$ hole doping, with trial wave functions independently optimized at $\Theta=0$, $0.1$, $0.2$, and $0.4$. In the small-sign regime, larger values of
$\Theta$ generally lead to lower projected energies at a given
average sign. This suggests that optimizing the trial wave function
at a larger $\Theta$ allows VPQMC to reach lower energies before
the sign problem becomes prohibitive.

Notably, the additional energy gain from increasing $\Theta$
from $0.2$ to $0.4$ becomes apparent primarily at small average
signs. Over a broad range of practically accessible average signs,
optimizing at $\Theta=0.2$ yields energies comparable to, or even
slightly lower than, those obtained at $\Theta=0.4$. This choice reduces the cost of automatic differentiation and,
more importantly, alleviates the sign problem during optimization,
thereby substantially lowering the overall computational cost
of VPQMC.

\begingroup
\setlength{\intextsep}{5pt}
\begin{figure}[H]
\centering
\includegraphics[width=.65\columnwidth]{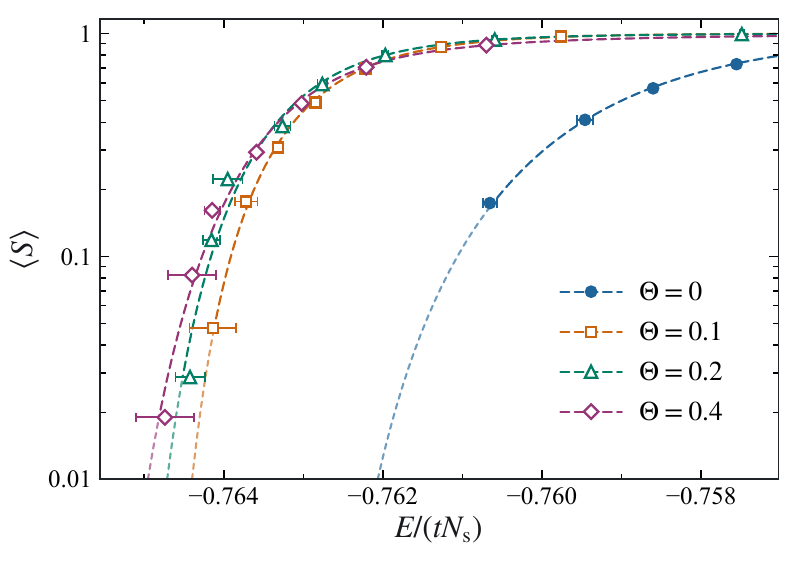}
\caption{\textbf{Average sign versus projected energy.}
Average sign $\langle S\rangle$ as a function of the projected
energy per site for the $16\times4$ Hubbard model with trial
wave functions optimized at different target projection times
$\Theta$. The symbols represent PQMC measurements for
$0\leq\tau\leq1.0$. The dashed curves are guides to the eye,
with lighter segments indicating extrapolations.}
\label{fig:sm_energy_sign}
\end{figure}

\clearpage
\section{Section~IV.~The details of Variational Optimization for Hubbard model at \texorpdfstring{$t'/t = 0$}{t'/t = 0} }
\label{sec:sm_variational_optimization}

In the main text, we show that a trial wave function with filled stripe order can be obtained via variational optimization starting from random initial parameters. Here, we present further details of this optimization for the $16\times4$ and $16\times16$ lattices at $t'=0$. For each lattice, we perform three independent optimizations at $\Theta=0.2$, each starting from a completely random set of variational parameters.

\subsection{\texorpdfstring{$16\times4$ lattice}{16 x 4 lattice}}
\label{sec:sm_optimization_16x4_tp0}

On the $16\times4$ lattice, all three independent optimizations converge to nearly the same projected energy [\Fig{fig:sm_16x4_tp0_trial}(a)]. Across different random initializations, the stripe positions vary among the optimized trial states, but all three exhibit filled stripes with spin and charge periods $\lambda_s=16a_0$ and $\lambda_c=8a_0$, respectively [\Fig{fig:sm_16x4_tp0_trial}(b,c)]. This consistency demonstrates that our variational optimization is efficient and initialization-agnostic: without any prior knowledge of the target phase, it reliably avoids local-minimum trapping and converges to the global optimum regardless of the initial state.

\begin{figure}[H]
\centering
\includegraphics[width=\columnwidth]{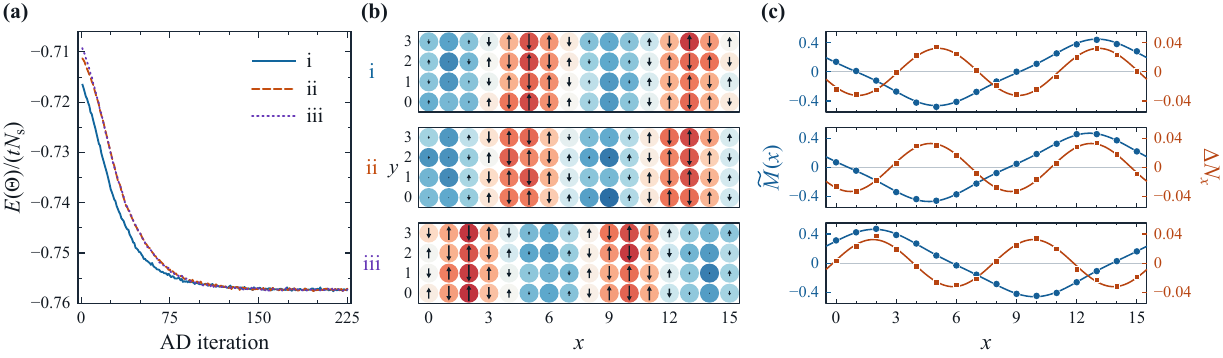}
\caption{\textbf{Optimized trial state on the $16\times4$ lattice at $t'/t=0$.}
(a) Projected energy per site versus AD iteration.
(b) Local charge modulation $\Delta N_i$ (color) and magnetization $M_i$ (arrows).
(c) Transversely averaged staggered magnetization $\tilde{M}(x)$
(circles) and charge modulation $\Delta N_x$ (squares).
Solid curves are Fourier fits.
The rows in (b) and (c) correspond to trajectories~i--iii in (a).}
\label{fig:sm_16x4_tp0_trial}
\end{figure}

\clearpage
\subsection{\texorpdfstring{$16\times16$ lattice}{16 x 16 lattice}}
\label{sec:sm_optimization_16x16_tp0}

Similarly, on the $16\times16$ lattice, all three optimized trial states exhibit filled stripes with dominant peaks in $S_c(\mathbf{q})$ at $(0,\pm\pi/4)$ and in $S_s(\mathbf{q})$ at $(\pi,\pi\pm\pi/8)$ or at symmetry-related momenta [\Fig{fig:sm_16x16_tp0_trial}(d)--(i)]. This consistency across independent runs demonstrates that the variational optimization is both robust and efficient. The spin modulation is nearly unidirectional in state~ii, while states~i and~iii also show a weaker orthogonal component. Nonetheless, upon subsequent imaginary-time evolution, all three states converge to unidirectional stripe order at symmetry-related momenta.

\begin{figure}[H]
\centering
\includegraphics[width=.88\columnwidth]{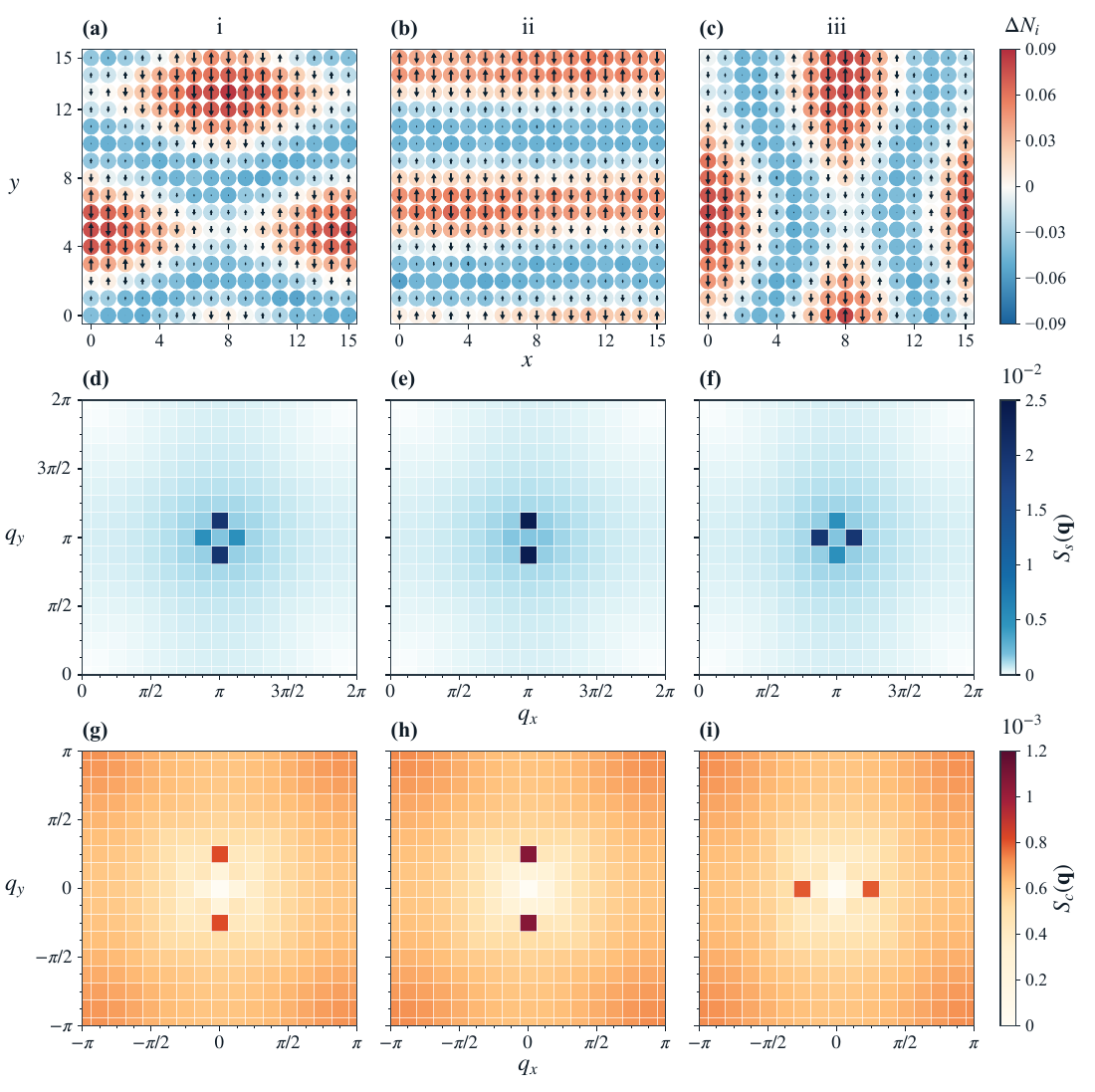}
\caption{\textbf{Optimized trial state on the $16\times16$ lattice at $t'/t=0$.}
Columns~i--iii correspond to the three optimization trajectories in
Fig.~3(a) of the main text.
(a)--(c) Local charge modulation $\Delta N_i$ (color) and
magnetization $M_i$ (arrows).
(d)--(f) Spin structure factor $S_s(\mathbf{q})$.
(g)--(i) Charge structure factor $S_c(\mathbf{q})$.}
\label{fig:sm_16x16_tp0_trial}
\end{figure}
\endgroup

\clearpage
\section{Section~V.~Stripe order for Hubbard model at \texorpdfstring{$t'/t = -0.2$}{t'/t = -0.2} }
\label{sec:stripe}

In the main text, we present results on stripe order in the Hubbard model at $U/t = 8$ and $1/8$ hole doping for $t'/t = 0$ and $t'/t = -0.2$, with the latter corresponding to the parameter regime of hole-doped cuprates. In this section, we provide detailed results across different system sizes. We identify the stripe order from the charge and spin profiles of the optimized trial states and examine how its periodicity and filling depend on the lattice size and next-nearest-neighbor hopping $t'$. Moreover, as imaginary-time evolution projects the state toward the true ground state, the broken symmetries of the trial state are restored in finite-size systems; we therefore identify the stripe order by examining the robust peaks of the structure factors in momentum space.

\subsection{\texorpdfstring{Stripe pattern in $16\times16$ lattice}
{16 x 16 lattice}}
\label{sec:sm_optimization_16x16_tpm02}

\begin{figure}[H]
\centering
\includegraphics[width=\columnwidth]{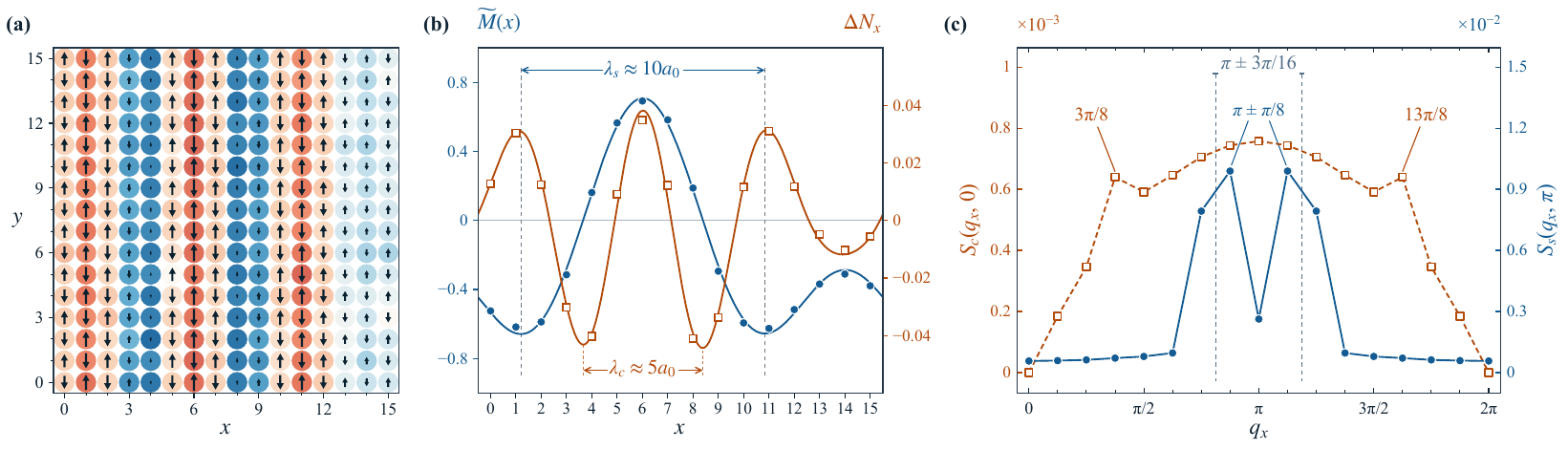}
\caption{\textbf{Optimized trial state on the $16\times16$ lattice at $t'/t=-0.2$.}
(a) Local charge modulation $\Delta N_i$ (color) and magnetization $M_i$ (arrows).
(b) Transversely averaged staggered magnetization $\tilde{M}(x)$
(circles) and charge modulation $\Delta N_x$ (squares).
(c) Charge and spin structure factors $S_c(q_x,0)$ (orange squares, left axis)
and $S_s(q_x,\pi)$ (blue circles, right axis) after projecting an
optimized trial state to $\tau=0.5$. The charge structure factor has local
maxima at $q_x=\pm3\pi/8$ (modulo $2\pi$), corresponding to the $2/3$-filled stripes. The spin structure factor is enhanced
at the allowed momenta on either side of the spin ordering wave vectors
$q_x=\pi\pm3\pi/16$ (vertical dashed lines) expected for $2/3$-filled stripes.}
\label{fig:sm_16x16_tpm02_profiles}
\end{figure}

As shown in \Fig{fig:sm_16x16_tpm02_profiles}, the stripe pattern in the optimized trial wave function, obtained from random initial variational parameters, appears to be incommensurate with the system size along $x$. The local charge and spin periods are $\lambda_c\approx5a_0$ and $\lambda_s\approx10a_0$, respectively. This pattern is close to the $2/3$-filled stripe order observed in the $L_x = 32$ systems (see the main text), which has charge and spin periods of $16a_0/3$ and $32a_0/3$, respectively.

To further demonstrate the reliability of our results, we perform imaginary-time evolution on the optimized trial wave function. Following imaginary-time evolution, we examine the charge and spin structure factors in momentum space. Because of the incommensurability of the stripe order with the system size, the structure factors do not exhibit a single sharp peak in momentum space. Nevertheless, clear peaks corresponding to $\lambda_c \approx 5a_0$ and $\lambda_s \approx 10a_0$ still appear and remain robust under imaginary-time evolution [see \Fig{fig:sm_16x16_tpm02_profiles}(c)].

\begin{figure}[H]
\centering
\includegraphics[width=0.95\columnwidth]{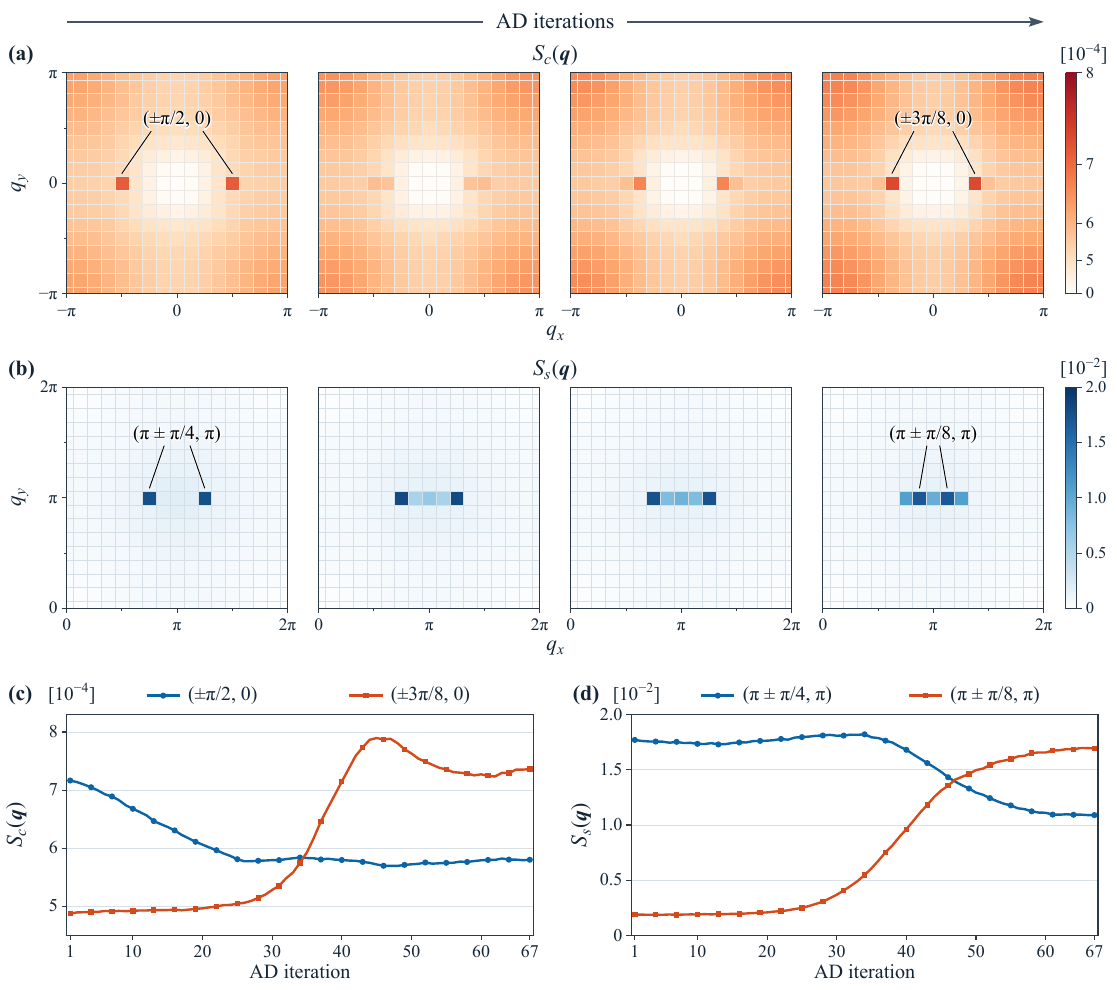}
\caption{\textbf{Evolution of the charge and spin structure factors during variational optimization on the $16\times16$ lattice at $t'/t=-0.2$.}
The optimization starts from a half-filled stripe state.
(a,b) Charge and spin structure factors $S_c(\mathbf{q})$ and $S_s(\mathbf{q})$, respectively, of the trial states ($\tau=0$) at different stages of optimization (from left to right).
(c,d) Evolution of the corresponding structure factors at the indicated momenta.}
\label{fig:sm_16x16_tpm02_evolution}
\end{figure}

Note that this result contrasts with the half-filled stripe, where the charge and spin modulations are commensurate with the system size and have periods $\lambda_c = 4a_0$ and $\lambda_s = 8a_0$. To further corroborate our finding and test its stability against this commensurate order, we also perform the variational optimization starting directly from an initial state with a half-filled stripe pattern. Despite this initialization, the trial wave function relaxes to a state consistent with that obtained from random initial parameters. Specifically, the peak in the charge structure factor $S_c(\mathbf{q})$ shifts from $(\pm \pi/2, 0)$, corresponding to the half-filled stripe, to $(\pm 3\pi/8, 0)$, corresponding to the $2/3$-filled stripe [\Fig{fig:sm_16x16_tpm02_evolution}(a,c)]. Likewise, the peak in the spin structure factor $S_s(\mathbf{q})$ shifts from $(\pi \pm \pi/4, \pi)$, associated with the half-filled stripe, to $(\pi \pm \pi/8, \pi)$, close to that expected for the $2/3$-filled stripe [\Fig{fig:sm_16x16_tpm02_evolution}(b,d)]. Taken together, these results strongly indicate that the half-filled stripe is not the dominant order and that this incommensurate stripe pattern is more stable on the $16\times 16$ lattice at $t'/t = -0.2$ and $1/8$ hole doping.

\subsection{\texorpdfstring{Stripe patterns in $32\times L_y$ lattice}
{32 x Ly lattice}}
\label{sec:sm_optimization_32Ly_tpm02}

Because the dominant stripe pattern on the $16\times 16$ lattice is incommensurate with the system size, we next investigate larger lattices. In the main text, we demonstrate that a robust $2/3$-filled stripe order emerges on the $32\times 32$ and $32\times 16$ lattices, indicating that it is dominant in $32\times L_y$ systems when $L_y$ is sufficiently large. Below, we present more systematic results on the $2/3$-filled stripe order across $32\times L_y$ lattices of varying widths.

\begin{figure}[H]
\centering
\includegraphics[width=\columnwidth]{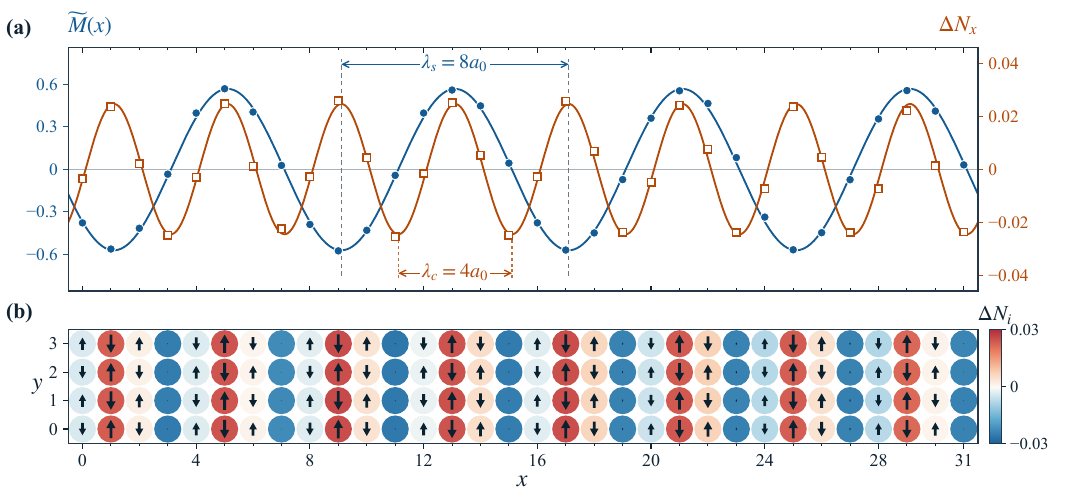}
\caption{
\textbf{Optimized trial state on the $32\times4$ lattice at $t'/t=-0.2$.}
The spin and charge periods $\lambda_s=8a_0$ and $\lambda_c=4a_0$
correspond to half-filled stripes.
Both periods are commensurate with the system size along $x$.}
\label{fig:sm_32x4_tpm02_profiles}
\end{figure}

\begin{figure}[H]
\centering
\includegraphics[width=\columnwidth]{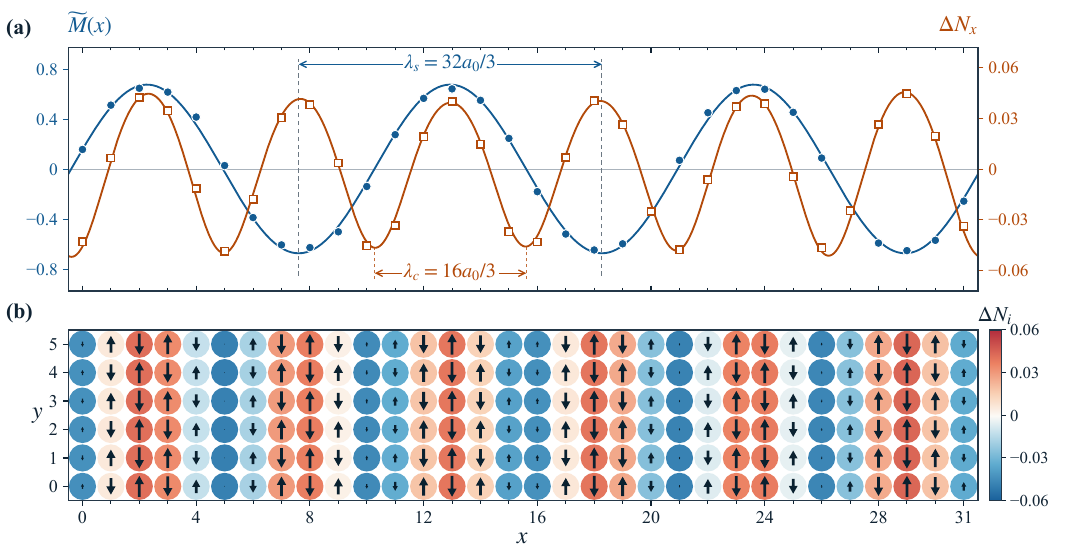}
\caption{\textbf{Optimized trial state on the $32\times6$ lattice at $t'/t=-0.2$.}
The dominant spin and charge periods $\lambda_s=32a_0/3$ and $\lambda_c=16a_0/3$
correspond to $2/3$-filled stripes.
Both periods are commensurate with the system size along $x$.}
\label{fig:sm_32x6_tpm02_profiles}
\end{figure}

\begin{figure}[H]
\centering
\includegraphics[width=\columnwidth]{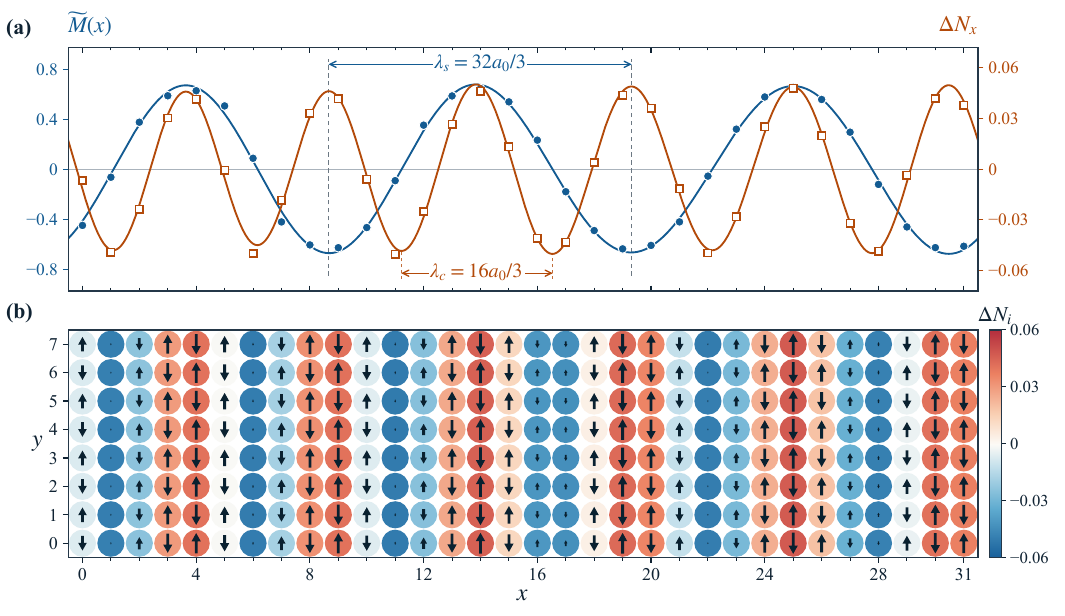}
\caption{\textbf{Optimized trial state on the $32\times8$ lattice at $t'/t=-0.2$.}
The dominant spin and charge periods $\lambda_s=32a_0/3$ and $\lambda_c=16a_0/3$
correspond to $2/3$-filled stripes.
Both periods are commensurate with the system size along $x$.}
\label{fig:sm_32x8_tpm02_profiles}
\end{figure}

\begin{figure}[H]
\centering
\includegraphics[width=\columnwidth]{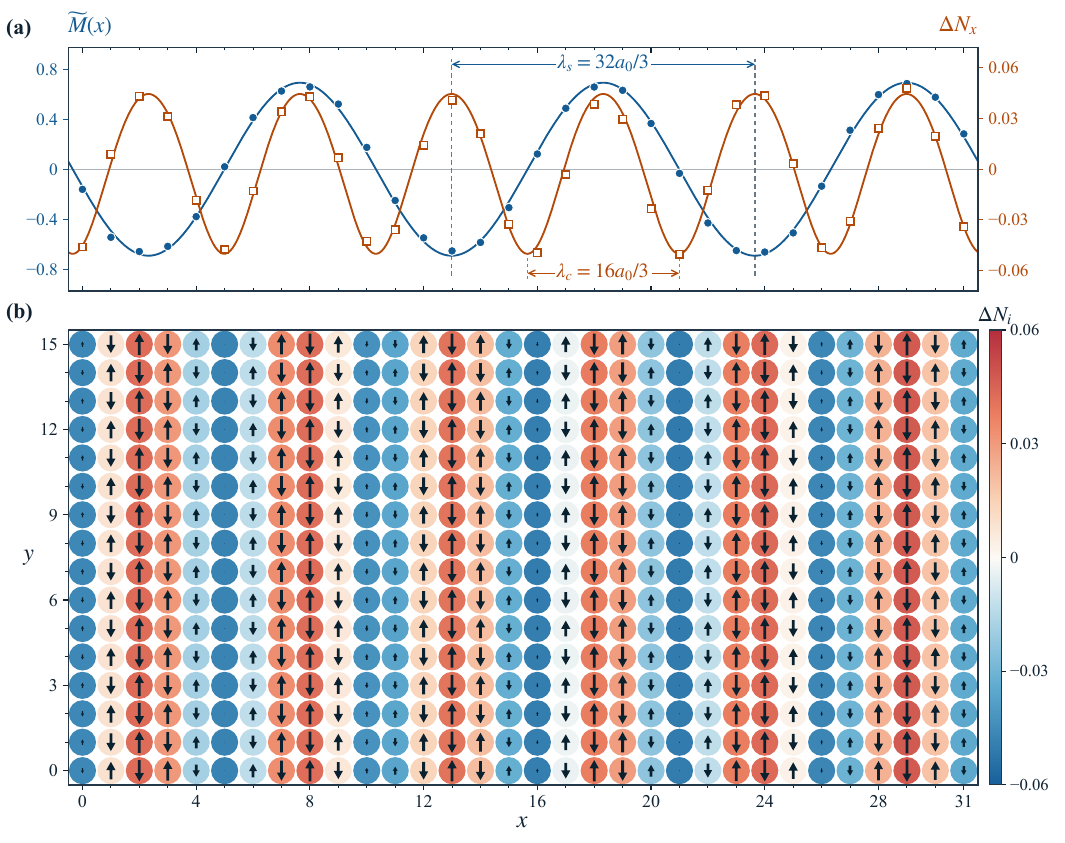}
\caption{\textbf{Optimized trial state on the $32\times16$ lattice at $t'/t=-0.2$.}
The dominant spin and charge periods $\lambda_s=32a_0/3$ and $\lambda_c=16a_0/3$
correspond to $2/3$-filled stripes.
Both periods are commensurate with the system size along $x$.}
\label{fig:sm_32x16_tpm02_profiles}
\end{figure}

To demonstrate the dominant stripe patterns, we examine the spatial profiles of the local spin and charge modulations in the optimized trial wave functions. On the $32\times 4$ lattice [\Fig{fig:sm_32x4_tpm02_profiles}], we find that the dominant order is a half-filled stripe with charge and spin periods $\lambda_c = 4a_0$ and $\lambda_s = 8a_0$, respectively, consistent with state-of-the-art density-matrix renormalization group (DMRG) studies~\cite{Zhang2024ScienceHubbard}. Owing to the narrow width, this half-filled stripe order is stabilized in this $L_y=4$ ladder system. When the width is increased to $L_y=6$ [\Fig{fig:sm_32x6_tpm02_profiles}], the dominant order transitions to a $2/3$-filled stripe with charge and spin periods $\lambda_c = 16a_0/3$ and $\lambda_s = 32a_0/3$, respectively, which is also observed in DMRG calculations~\cite{Zhang2024ScienceHubbard}. For wider systems approaching the two-dimensional limit, our results demonstrate that the $2/3$-filled stripe order remains dominant at $L_x = 32$. Specifically, pronounced $2/3$-filled stripe patterns appear in the optimized trial wave functions on the $32\times 8$ and $32\times 16$ lattices, as shown in Figs.~\ref{fig:sm_32x8_tpm02_profiles} and~\ref{fig:sm_32x16_tpm02_profiles}. Upon imaginary-time evolution toward the true ground state, this $2/3$-filled stripe order remains robust, as evidenced by the pronounced peaks in the momentum-space structure factors for the $32\times 16$ and $32\times 32$ lattices presented in the main text.

\raggedright

\bibliography{ref}